\documentclass[10pt,reqno]{amsart}

\usepackage{amsmath,amssymb,amsfonts,dsfont}
\usepackage{cite,graphicx,xcolor,hyperref}

\usepackage{mathtools}
  \mathtoolsset{showonlyrefs=true}

\newcommand{\me}{\mathrm{e}}

\author{K.\,A. Rybakov, I.\,L. Sotskova}

\title[Algorithms of the Spectral Method for Analyzing Control Systems]{Algorithms of the Spectral Method for Analyzing Control Systems in Unbounded Domains of Time and Phase Coordinates}

\begin{document}

\maketitle

\begin{center}

\vskip -3.5ex

Moscow Aviation Institute (State Technical University);\\
125993, Moscow, Volokolamskoe Hwy, 4;\\
rkoffice@mail.ru
\end{center}

\vskip 2.5ex

\textbf{Abstract.} The paper considers the computational framework of the spectral method for analyzing diffusion-type control systems in unbounded domains of variation of time and phase coordinates, namely, algorithms for calculating non-stationary transfer functions of elementary links with respect to Laguerre and Hermite polynomials and functions.

\vskip 0.5ex


\vskip 0.5ex


\makeatletter{\renewcommand*{\@makefnmark}{}
\footnotetext{Translated from Russian. Originally published as: Rybakov, K.A.; Sotskova, I.L. Spectral method algorithms for control system analysis in unbounded areas of time and phase coordinates. \textit{Trudy~MAI} \textbf{2004}, \textit{No.~16}.}}\makeatother

\section{Introduction}

In the analysis of diffusion-type control systems subject to random disturbances in the form of white noise, it becomes necessary to solve the Fokker--Planck--Kolmogorov (FPK) equation, which describes the evolution of the probability density of the state vector~\cite{Ref1}. Existing methods for analyzing non-stationary systems are based on the following forms of mathematical description: differential and difference equations, integral equations and their difference analogs, integral transforms, and spectral transforms. The use of the spectral form of mathematical description makes it possible to formalize the process of solving and studying the FPK equation for various domains of variation of time and phase coordinates and for various formulations of boundary value problems. In solving the problem of analyzing stochastic control systems with bounded domains of variation of time and phase coordinates, the computational framework of the spectral method for non-stationary finite intervals is used~\cite{Ref2, Ref3}. In the case of unbounded domains, it is proposed to use Laguerre polynomials and functions orthogonal in $L_2([0,+\infty))$, as well as Hermite polynomials and functions orthogonal in $L_2((-\infty,+\infty))$ (with the corresponding weights).

\section{Laguerre Polynomials}

We define the Laguerre polynomials as follows~\cite{Ref4}:
\begin{equation}\label{eq1}
  L_j^\alpha(x) = (-1)^j x^{-\alpha} \, \me^x \, \frac{d^j}{dx^j} \, (x^{\alpha+j} \, \me^{-x}),
\end{equation}
where $\alpha > -1$ is a parameter (to simplify the notation, we omit the index $\alpha$). In the space $L_2([0,+\infty))$, the polynomials $L_j(\cdot)$ $(j = 0,1,\ldots)$ are pairwise orthogonal with weight $\rho(x) = x^\alpha \, \me^{-x}$, i.e.,
\begin{equation*}
  \bigl( L_i(\cdot),L_j(\cdot) \bigr)_{L_2([0,+\infty);\rho(\cdot))} = \int_0^{+\infty} {\rho(x) L_i(x) L_j(x) dx} = \begin{cases}
    d_j & \text{for} ~ i = j, \\
    0 & \text{for} ~ i \neq j,
  \end{cases}
\end{equation*}
where $d_j$ is defined through the gamma function $\Gamma$, i.e., the Euler integral of the second kind, namely
\begin{equation}\label{eq2}
  d_j = \| L_j(\cdot) \|_{L_2([0,+\infty);\rho(\cdot))}^2 = j! \, \Gamma(\alpha + j + 1), \ \ \ \Gamma(\alpha) = \int_0^{+\infty} {x^{\alpha-1} \, \me^{-x} dx}.
\end{equation}

Below, to determine the non-stationary transfer functions of elementary links, we use normalized Laguerre polynomials as a basis of $L_2([0,+\infty);\rho(\cdot))$:
\begin{equation}\label{eq3}
  l_j(x) = \frac{L_j(x)}{\sqrt{d_j}} \ \ \ (j = 0,1,\ldots).
\end{equation}

\begin{figure}[ht]
  \centering
  \includegraphics[scale = 1.0]{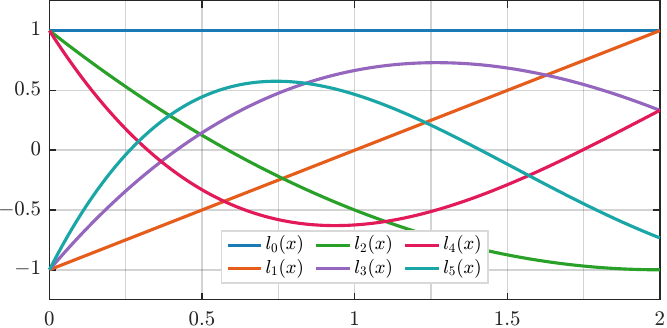}
  \vskip -1ex
  \caption{Plots of normalized Laguerre polynomials $l_0(x), l_1(x), \ldots, l_5(x)$ for $\alpha = 0$.}
\end{figure}

The Laguerre polynomials satisfy the following recurrence relation~\cite{Ref4}, which allows one to find $L_j(x)$ for any $j \geqslant 1$:
\begin{equation}\label{eq4}
  L_{j+1}(x) = (x - \alpha - 2j - 1) L_j(x) - j (\alpha + j) L_{j-1}(x),
\end{equation}
and $L_0(x)$ can be obtained directly from definition~\eqref{eq1} (usually this formula is used to determine $L_j(x)$ starting from $L_2(x)$, but we also use it to determine $L_1(x)$, since in this case the second term $j (\alpha + j) L_{j-1}(x)$ vanishes for any $L_{-1}(x)$), so that
\begin{align*}
  L_0(x) & = 1, \\
  L_1(x) & = x - \alpha - 1, \\
  L_2(x) & = x^2 - (2\alpha + 4) x + \alpha^2 + 3\alpha + 2, \\
  L_3(x) & = x^3 - (3\alpha + 9) x^2 + (3\alpha^2 + 15\alpha + 18) x - \alpha^3 - 6\alpha^2 - 11\alpha - 6, \ \ \ \dots
\end{align*}

In addition to recurrence relations, we can derive a general formula for the polynomials $L_j(\cdot)$ in explicit form. For this purpose, we find the $j$th-order derivative of the function $g(x) = x^{\alpha + j} \, \me^{-x}$ by the Leibniz formula:
\begin{equation*}
  \frac{d^j}{dx^j} (x^{\alpha + j} \, \me^{-x}) = \sum\limits_{k = 0}^j C_j^k \, \frac{d^k x^{\alpha + j}}{dx^k} \, \frac{d^{j - k} \, \me^{-x}}{dx^{j - k}} = x^\alpha \, \me^{-x} \sum\limits_{k = 0}^j (-1)^k C_j^k (\alpha + j)^{[j - k]} x^k,
\end{equation*}
hence
\begin{equation}\label{eq5}
  L_j(x) = \sum\limits_{k = 0}^j (-1)^{j + k} C_j^k (\alpha + j)^{[j - k]} x^k,
\end{equation}
where $C_j^k = j! / (k! \, (j - k)!)$ and $(\alpha + j)^{[j - k]}$ is the falling factorial: $t^{[k]} = t(t - 1) \ldots (t - k + 1)$.

\section{Spectral Characteristics of Elementary Links \\ with Respect to Laguerre Polynomials}\label{secLagPol}

In this section, we calculate the spectral characteristics of elementary links (differentiating, integrating, amplifying, and multiplying)~\cite{Ref2, Ref3} with respect to orthonormal Laguerre polynomials according to rules~\eqref{eqP1}--\eqref{eqP7} given in the Appendix.

To determine the matrix of the two-dimensional non-stationary transfer function (2D-NTF) of the differentiating link of the second kind, we find the derivative of both sides of equality~\eqref{eq4}:
\begin{equation}\label{eq6}
  L'_{j + 1}(x) = L_j(x) + (x - \alpha - 2j - 1) L'_j(x) - j (\alpha + j) L'_{j - 1}(x),
\end{equation}
and use the recurrence relation connecting $L_{j + 1}(x)$, $L_j(x)$, and $L'_j(x)$:
\begin{equation}\label{eq7}
  L_{j + 1}(x) = (x - \alpha - j - 1) L_j(x) - x L'_j(x).
\end{equation}

Equating the right-hand sides of~\eqref{eq4} and~\eqref{eq7}, we express $x L_j'(x)$:
\begin{equation*}
  x L'_j(x) = j L_j(x) + j (\alpha + j) L_{j - 1}(x),
\end{equation*}
and then substitute it into~\eqref{eq6}, which takes the form
\begin{equation}\label{eq8}
  L'_{j + 1}(x) = (1 + j) L_j(x) + j (\alpha + j) L_{j - 1}(x) - (\alpha + 2j + 1) L'_j(x) - j (\alpha + j) L'_{j - 1}(x).
\end{equation}

The elements of the non-normalized 2D-NTF of the differentiating link of the second kind are determined by rule~\eqref{eqP1}; therefore, we consider the product $L_i(x) L'_{j + 1}(x)$:
\begin{align*}
  L_i(x) L'_{j + 1}(x) & = (1 + j) L_i(x) L_j(x) + j (\alpha + j) L_i(x) L_{j - 1}(x) \\
  & \ \ \ {} - (\alpha + 2j + 1) L_i(x) L'_j(x) - j (\alpha + j) L_i(x) L'_{j - 1}(x),
\end{align*}
hence
\begin{equation}\label{eq9}
  \tilde{\mathcal{P}}_{ij + 1} = (1 + j) \Delta_{ij} + j (\alpha + j) \Delta_{ij - 1} - (\alpha + 2j + 1) \tilde{\mathcal{P}}_{ij} - j (\alpha + j) \tilde{\mathcal{P}}_{ij - 1},
\end{equation}
where
\begin{equation}\label{eq10}
  \Delta_{ij} = \begin{cases}
    d_j & \text{for} ~ i = j, \\
    0 & \text{for} ~ i \neq j.
  \end{cases}
\end{equation}

The initial conditions for~\eqref{eq9} are calculated by rule~\eqref{eqP1}:
\begin{equation*}
  \tilde{\mathcal{P}}_{i0} = \int_0^{+\infty} {\rho(x) L_i(x) \, \frac{dL_0(x)}{dx} \, dx} = 0.
\end{equation*}
Since $\Delta_{ij} = 0$ for $i \neq j$, formula~\eqref{eq9} together with the initial conditions yields $\tilde{\mathcal{P}}_{ij} = 0$ for $i \geqslant j$. Thus, the rule for calculating the elements of the normalized 2D-NTF of the differentiating link of the second kind can be written as
\begin{equation}\label{eq11}
  \mathcal{P}_{ij} = \frac{\tilde{\mathcal{P}}_{ij}}{\sqrt{d_i d_j}},
\end{equation}
where
\begin{equation*}
  \tilde{\mathcal{P}}_{ij} = \begin{cases}
    \displaystyle 0 & \text{for} ~ i > j - 1, \\
    \displaystyle j \Delta_{ij - 1} + (j - 1) (\alpha + j - 1) \Delta_{ij - 2} \\
    \displaystyle \ \ \ {} - (\alpha + 2j - 1) \tilde{\mathcal{P}}_{ij - 1} - (j - 1) (\alpha + j - 1) \tilde{\mathcal{P}}_{ij - 2} & \text{for} ~ i \leqslant j - 1.
  \end{cases}
\end{equation*}
In turn, the 2D-NTF of the differentiating link of the first kind is determined by rule~\eqref{eqP2}, while $L_j(0) = (-1)^j (\alpha + j)^{[j]}$.

Differentiating~\eqref{eq8} $n - 1$ times, we obtain
\begin{equation}\label{eq12}
  L_{j + 1}^{(n)}(x) = (1 + j) L_j^{(n - 1)}(x) + j (\alpha + j) L_{j - 1}^{(n - 1)}(x) - (\alpha + 2j + 1) L_j^{(n)}(x) - j (\alpha + j) L_{j - 1}^{(n)}(x).
\end{equation}
Then, using the rule for determining the elements of the non-normalized 2D-NTF of the $n$th-order differentiating link~\eqref{eqP3}, we derive
\begin{equation}\label{eq13}
  \tilde{\mathcal{P}}_{ij + 1}^n = (1 + j) \tilde{\mathcal{P}}_{ij}^{n - 1} + j (\alpha + j) \tilde{\mathcal{P}}_{ij - 1}^{n - 1} - (\alpha + 2j + 1) \tilde{\mathcal{P}}_{ij}^n - j (\alpha + j) \tilde{\mathcal{P}}_{ij - 1}^n.
\end{equation}
Setting $\tilde{\mathcal{P}}_{ij}^0 = \Delta_{ij}$ and taking the initial conditions into account, we obtain the rule for calculating the elements of the normalized 2D-NTF of the $n$th-order differentiating link:
\begin{equation}\label{eq14}
  \mathcal{P}_{ij}^n = \frac{\tilde{\mathcal{P}}_{ij}^n}{\sqrt{d_i d_j}},
\end{equation}
where
\begin{equation*}
  \tilde{\mathcal{P}}_{ij}^n = \begin{cases}
    \displaystyle \Delta_{ij} & \text{for} ~ n = 0, \\
    \displaystyle 0 & \text{for} ~ i > j - n, \\
    \displaystyle j \tilde{\mathcal{P}}_{ij - 1}^{n - 1} + (j - 1)(\alpha + j - 1) \tilde{\mathcal{P}}_{ij - 2}^{n - 1} \\
    \displaystyle \ \ \ {} - (\alpha + 2j - 1) \tilde{\mathcal{P}}_{ij - 1}^n - (j - 1)(\alpha + j - 1) \tilde{\mathcal{P}}_{ij - 2}^n & \text{for} ~ i \leqslant j - n.
  \end{cases}
\end{equation*}

To calculate the elements of the non-normalized 2D-NTF of the integrating link~\eqref{eqP4}, we integrate both sides of equality~\eqref{eq8}:
\begin{equation*}
  L_{j + 1}(x) = (1 + j) \int_0^x {L_j(\xi) d\xi} + j (\alpha + j) \int_0^x {L_{j - 1}(\xi) d\xi} - (\alpha + 2j + 1) L_j(x) - j (\alpha + j) L_{j - 1}(x),
\end{equation*}
then
\begin{align*}
  L_i(x) \int_0^x {L_j(\xi) d\xi} & = \frac{1}{1 + j} \, \bigl( L_i(x) L_{j + 1}(x) + (\alpha + 2j + 1) L_i(x) L_j(x) \\
  & \ \ \ {} + j (\alpha + j) L_i(x) L_{j - 1}(x) \bigr) - \frac{j(\alpha + j)}{1 + j} \, L_i(x) \int_0^x {L_{j - 1}(\xi) d\xi},
\end{align*}
hence
\begin{equation}\label{eq15}
  \tilde P_{ij}^{-1} = \frac{1}{1 + j} \, \bigl( \Delta_{ij + 1} + (\alpha + 2j + 1) \Delta_{ij} + j (\alpha + j) \Delta_{ij - 1} - j (\alpha + j) \tilde P_{ij - 1}^{-1} \bigr).
\end{equation}
Taking the resulting expression into account, we write the formula for the elements of the normalized 2D-NTF of the integrating link:
\begin{equation}\label{eq16}
  P_{ij}^{-1} = \frac{\tilde P_{ij}^{-1}}{\sqrt{d_i d_j}},
\end{equation}
where $\tilde P_{ij}^{-1}$ is calculated by~\eqref{eq15}.

We can also derive the recurrence relation for the 2D-NTF of the $n$th-order integrating link~\eqref{eqP5}. Omitting the obvious transformations, we finally obtain
\begin{equation}\label{eq17}
  P_{ij}^{-n} = \frac{\tilde P_{ij}^{-n}}{\sqrt{d_i d_j}},
\end{equation}
where
\begin{equation*}
  \tilde P_{ij}^{-n} = \begin{cases}
    \displaystyle \Delta_{ij} & \text{for} ~ n = 0, \\[0.75ex]
    \displaystyle \frac{1}{1 + j} \, \bigl(\tilde P_{ij + 1}^{-n+1} + (\alpha + 2j + 1) \tilde P_{ij}^{-n+1} \\
    \displaystyle \ \ \ {} + j (\alpha + j) \tilde P_{ij - 1}^{-n+1} - j (\alpha + j) \tilde P_{ij - 1}^{-n}\bigr) & \text{for} ~ n > 0.
  \end{cases}
\end{equation*}

Consider the 2D-NTF of the amplifying link with transfer coefficient $w(x)$. To use rule~\eqref{eqP6}, we transform the product $w(x) L_i(x) L_{j + 1}(x)$:
\begin{equation}\label{eq18}
  \begin{aligned}
    w(x) L_i(x) L_{j + 1}(x) & = w(x) L_{i + 1}(x) L_j(x) + 2 (i - j) w(x) L_i(x) L_j(x) \\
    & \ \ \ {} + i (\alpha + i) w(x) L_{i - 1}(x) L_j(x) - j (\alpha + j) w(x) L_i(x) L_{j - 1}(x);
  \end{aligned}
\end{equation}
consequently, the elements of the non-normalized 2D-NTF of the amplifying link satisfy the relation
\begin{equation}\label{eq19}
  \tilde W_{ij + 1} = \tilde W_{i + 1j} + 2 (i - j) \tilde W_{ij} + i (\alpha + i) \tilde W_{i - 1j} - j (\alpha + j) \tilde W_{ij - 1},
\end{equation}
and the elements $\tilde W_{j0} = \tilde W_{0j}$ are calculated by definition in accordance with the given function $w(\cdot)$. Multiplying $\tilde W_{ij}$ by the normalizing coefficient, we obtain the elements of the normalized 2D-NTF of the amplifying link:
\begin{equation}\label{eq20}
  W_{ij} = \frac{\tilde W_{ij}}{\sqrt{d_i d_j}}.
\end{equation}

In the special case $w(x) = x^n$, the calculation of the matrix $\tilde W$ is simplified. From relation~\eqref{eq4} it follows that
\begin{equation}\label{eq21}
  x^{n + 1} L_i(x) L_j(x) = x^n L_i(x) L_{j + 1}(x) + (\alpha + 2j + 1) x^n L_i(x) L_j(x) + j (\alpha + j) x^n L_i(x) L_{j - 1}(x);
\end{equation}
therefore, denoting by $\tilde A_{ij}^n$ the elements of the non-normalized 2D-NTF of the amplifying link with transfer coefficient $w(x) = x^n$, we obtain the recurrence relation
\begin{equation}\label{eq22}
  \tilde A_{ij}^{n + 1} = \tilde A_{ij + 1}^n + (\alpha + 2j + 1) \tilde A_{ij}^n + j (\alpha + j) \tilde A_{ij - 1}^n.
\end{equation}
Since the matrix $\Delta$ is diagonal, we have
\begin{equation*}
  \tilde A_{ij}^1 = \Delta_{ij + 1} + (\alpha + 2j + 1) \Delta_{ij} + j (\alpha + j) \Delta_{ij - 1} = 0
\end{equation*}
under the condition $|i - j| > 1$; by induction, it is easy to prove that $\tilde A_{ij}^n = 0$ for $|i - j| > n$. Consequently, the matrix $\tilde A^n$ has $2n + 1$ diagonals with nonzero elements. Furthermore, taking into account the symmetry of the matrix $\tilde A^n$, we finally obtain the expression for the normalized 2D-NTF of the amplifying link with transfer coefficient $w(x) = x^n$:
\begin{equation}\label{eq23}
  A_{ij}^n = \frac{\tilde A_{ij}^n}{\sqrt{d_i d_j}},
\end{equation}
where
\begin{equation*}
  \tilde A_{ij}^n = \begin{cases}
    \displaystyle \Delta_{ij} & \text{for} ~ n = 0, \\
    \displaystyle 0 & \text{for} ~ |i - j| > n, \\
    \displaystyle \tilde A_{ij + 1}^{n - 1} + (\alpha + 2j + 1) \tilde A_{ij}^{n - 1} + j (\alpha + j) \tilde A_{ij - 1}^{n - 1} & \text{for} ~ i \leqslant j, \\
    \displaystyle \tilde A_{ji}^n & \text{for} ~ i > j.
  \end{cases}
\end{equation*}

To derive the recurrence relation connecting the elements of the non-normalized three-dimensional non-stationary transfer function (3D-NTF) of the multiplying link, we apply relation~\eqref{eq18}. Let the inequality $i \geqslant j \geqslant k$ hold; then
\begin{equation*}
  \begin{aligned}
    L_i(x) L_j(x) L_{k + 1}(x) & = L_i(x) L_{j + 1}(x) L_k(x) + 2(j - k) L_i(x) L_j(x) L_k(x) \\
    & \ \ \ {} + j (\alpha + j) L_i(x) L_{j - 1}(x) L_k(x) - k (\alpha + k) L_i(x) L_j(x) L_{k - 1}(x);
  \end{aligned}
\end{equation*}
therefore
\begin{equation}\label{eq24}
  \tilde V_{ijk + 1} = \tilde V_{ij + 1k} + 2(j - k) \tilde V_{ijk} + j (\alpha + j) \tilde V_{ij - 1k} - k (\alpha + k) \tilde V_{ijk - 1},
\end{equation}
and for $k = 0$ we have $\tilde V_{ijk} = \Delta_{ij}$, which follows from~\eqref{eq1} and~\eqref{eqP7}. If the indices $(i,j,k)$ do not satisfy the inequality $i \geqslant j \geqslant k$, they can be appropriately rearranged, since the three-dimensional matrix $\tilde V$ is symmetric with respect to any pair of indices. On this basis, we obtain the rule for the elements of the normalized 3D-NTF of the multiplying link:
\begin{equation}\label{eq25}
  V_{ijk} = \frac{\tilde V_{ijk}}{\sqrt{d_i d_j d_k}},
\end{equation}
where
\begin{equation*}
  \tilde{V}_{ijk} = \begin{cases}
    \displaystyle 0 & \text{for} ~ |i'-j'| > k', \\
    \displaystyle \Delta_{i'j'} & \text{for} ~ k' = 0, \\
    \displaystyle \tilde{V}_{i'j'+1 k'-1} + 2(j'-k'+1) \tilde{V}_{i'j'k'-1} \\
    \displaystyle \ \ \ {} + j' (\alpha+j') \tilde{V}_{i'j'-1 k'-1} - (k'-1)(\alpha+k'-1) \tilde{V}_{i'j'k'-2} & \text{for} ~ k' > 0,
  \end{cases}
\end{equation*}
and $(i',j',k')$ is a permutation of the indices $(i,j,k)$ such that $i' \geqslant j' \geqslant k'$.

In the particular case $\alpha = 0$, formulae~\eqref{eq11},~\eqref{eq14},~\eqref{eq16},~\eqref{eq17},~\eqref{eq20},~\eqref{eq23}, and~\eqref{eq25} are significantly simplified, and the matrices of the normalized 2D-NTFs of the differentiating and integrating links take a simple form:
\begin{equation*}
  \mathcal{P} = \left( \begin{array}{*{20}{c}}
    0 & 1 & -1 & 1 & \cdots \\
    0 & 0 & 1 & -1 & \cdots \\
    0 & 0 & 0 & 1 & \cdots \\
    0 & 0 & 0 & 0 & \cdots \\
    \vdots & \vdots & \vdots & \vdots & \ddots
  \end{array} \right), \ \ \
  P = \left( \begin{array}{*{20}{c}}
    1 & 0 & 0 & 0 & \cdots \\
    -1 & 1 & 0 & 0 & \cdots \\
    1 & -1 & 1 & 0 & \cdots \\
    -1 & 1 & -1 & 1 & \cdots \\
    \vdots & \vdots & \vdots & \vdots & \ddots
  \end{array} \right), \ \ \
  P^{-1} = \left( \begin{array}{*{20}{c}}
    1 & 0 & 0 & 0 & \cdots \\
    1 & 1 & 0 & 0 & \cdots \\
    0 & 1 & 1 & 0 & \cdots \\
    0 & 0 & 1 & 1 & \cdots \\
    \vdots & \vdots & \vdots & \vdots & \ddots
  \end{array} \right),
\end{equation*}
i.e.,
\begin{align}
  \mathcal{P}_{ij} & = \begin{cases}
    0 & \text{for} ~ i \geqslant j, \\
    (-1)^{i + j + 1} & \text{for} ~ i < j;
  \end{cases} \label{eq26} \\
  P_{ij} & = \begin{cases}
    0 & \text{for} ~ i < j, \\
    (-1)^{i + j} & \text{for} ~ i \geqslant j;
  \end{cases} \label{eq27} \\
  P_{ij}^{-1} & = \begin{cases}
    1 & \text{for} ~ 0 \leqslant i - j \leqslant 1, \\
    0 & \text{for} ~ i - j < 0 ~ \vee ~ i - j > 1.
  \end{cases} \label{eq28}
\end{align}

As a basis for $L_2([0,+\infty))$, we can also use polynomials orthogonal with respect to the gamma distribution~\cite{Ref5} with weight $\eta(x,\alpha,k) = k^{\alpha + 1}{x^\alpha}{\me^{-kx}} / \Gamma(\alpha + 1)$, which are related to the Laguerre polynomials by
\begin{equation}\label{eq29}
  S_j^{\alpha,k}(x) = (-k)^j j! \, L_j^\alpha(kx).
\end{equation}

The spectral characteristics of operators with respect to the polynomials $S_j^{\alpha,k}(\cdot)$ are calculated by formulae analogous to~\eqref{eq11},~\eqref{eq14},~\eqref{eq16},~\eqref{eq17},~\eqref{eq20},~\eqref{eq23}, and~\eqref{eq25}.

\noeqref{eq26, eq27, eq28}

\section{Laguerre Functions}

Along with the polynomials, we consider the Laguerre functions, which are orthogonal with weight ${\lambda(x) = 1}$ and are defined using~\eqref{eq1}:
\begin{equation}\label{eq30}
  \Psi_j(x) = x^{\frac{\alpha}{2}} \, \me^{-\frac{x}{2}} L_j(x).
\end{equation}

Obviously, $\| L_j(\cdot) \|_{L_2([0,+\infty);\rho(\cdot))}^2 = \|\Psi_j(\cdot)\|_{L_2([0,+\infty))}^2 = d_j$ for any $j$; therefore, the normalized Laguerre functions are determined by
\begin{equation}\label{eq31}
  \psi_j(x) = \frac{\Psi_j(x)}{\sqrt{d_j}} \ \ \ (j = 0,1,\ldots).
\end{equation}

\begin{figure}[ht]
  \centering
  \includegraphics[scale = 1.0]{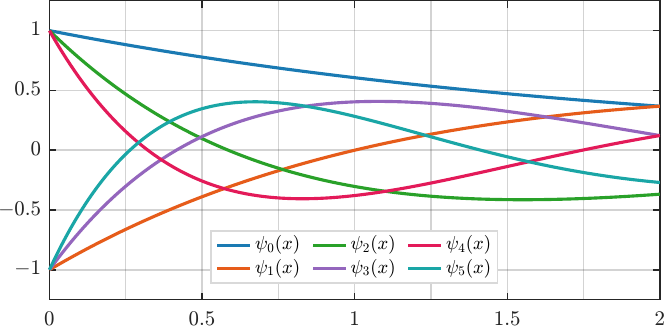}
  \vskip -1ex
  \caption{Plots of normalized Laguerre functions $\psi_0(x), \psi_1(x), \ldots, \psi_5(x)$ for $\alpha = 0$.}
\end{figure}

The recurrence relation for calculating $\Psi_j(x)$ is obtained from definition~\eqref{eq30} and relation~\eqref{eq4}:
\begin{equation}\label{eq32}
  \Psi_{j + 1}(x) = (x - \alpha - 2j - 1) \Psi_j(x) - j (\alpha + j) \Psi_{j - 1}(x), \ \ \ \Psi_0(x) = x^{\frac{\alpha}{2}} \, \me^{-\frac{x}{2}}.
\end{equation}

\section{Spectral Characteristics of Elementary Links \\ in the Basis of Laguerre Functions}\label{secLagFun}

The derivation of relations for the elements of the 2D-NTFs of elementary links is carried out in the same way as for the Laguerre polynomials. Transforming~\eqref{eq30} and~\eqref{eq32} yields
\begin{equation}\label{eq33}
  \Psi'_{j + 1}(x) = -\frac{1}{2} \, \Psi_{j + 1}(x) + \frac{1}{2} \, \Psi_j(x) + \frac{j (\alpha + j)}{2} \, \Psi_{j - 1}(x) - (\alpha + 2j + 1) \Psi'_j(x) - j (\alpha + j) \Psi'_{j - 1}(x),
\end{equation}
then
\begin{equation}\label{eq34}
  \tilde{\mathcal{P}}_{ij + 1} = -\frac{1}{2} \, \Delta_{ij + 1} + \frac{1}{2} \, \Delta_{ij} + \frac{j (\alpha + j)}{2} \, \Delta_{ij - 1} - (\alpha + 2j + 1) \tilde{\mathcal{P}}_{ij} - j (\alpha + j) \tilde{\mathcal{P}}_{ij - 1}.
\end{equation}

However, the matrix $\tilde{\mathcal{P}}$ can be calculated only when $\alpha \geqslant 0$; otherwise, the integral on the right-hand side of~\eqref{eqP1} diverges. Consider the case $\alpha = 0$. Taking~\eqref{eq34} and the initial conditions
\begin{equation*}
  \tilde{\mathcal{P}}_{i0} = \begin{cases}
    \displaystyle -\frac{1}{2} & \text{for} ~ i = 0, \\
    \displaystyle 0 & \text{for} ~ i \neq 0
  \end{cases}
\end{equation*}
into account, we find that the matrix $\tilde{\mathcal{P}}$ is upper triangular, i.e., $\tilde{\mathcal{P}}_{ij} = 0$ for $i > j$. Thus, the elements of the normalized 2D-NTF of the differentiating link of the second kind are calculated as
\begin{equation}\label{eq35}
  \mathcal{P}_{ij} = \frac{\tilde{\mathcal{P}}_{ij}}{\sqrt{d_i d_j}},
\end{equation}
where
\begin{equation*}
  \tilde{\mathcal{P}}_{ij} = \begin{cases}
    \displaystyle -\frac{1}{2} & \text{for} ~ i = j = 0, \\
    \displaystyle 0 & \text{for} ~ i > j, \\
    \displaystyle -\frac{1}{2} \, \Delta_{ij} + \frac{1}{2} \, \Delta_{ij - 1} + \frac{(j - 1)^2}{2} \, \Delta_{ij - 2} \\
    \displaystyle \ \ \ {} - (2j - 1) \tilde{\mathcal{P}}_{ij - 1} - (j - 1)^2 \tilde{\mathcal{P}}_{ij - 2} & \text{for} ~ i \leqslant j.
  \end{cases}
\end{equation*}

The relations for the elements of the normalized 2D-NTF of the $n$th-order differentiating link are analogous:
\begin{equation}\label{eq36}
  \mathcal{P}_{ij}^n = \frac{\tilde{\mathcal{P}}_{ij}^n}{\sqrt{d_i d_j}},
\end{equation}
where
\begin{equation*}
  \tilde{\mathcal{P}}_{ij}^n = \begin{cases}
    \displaystyle \Delta_{ij} & \text{for} ~ n = 0, \\
    \displaystyle 0 & \text{for} ~ i > j, \\
    \displaystyle \biggl( -\frac{1}{2} \biggr)^n & \text{for} ~ i = j = 0, \\
    \displaystyle -\frac{1}{2} \tilde{\mathcal{P}}_{ij}^{n - 1} + \frac{1}{2} \, \tilde{\mathcal{P}}_{ij - 1}^{n - 1} + \frac{(j - 1)^2}{2} \, \tilde{\mathcal{P}}_{ij - 2}^{n - 1} \\
    \displaystyle \ \ \ {} - (2j - 1) \tilde{\mathcal{P}}_{ij - 1}^n - (j - 1)^2 \tilde{\mathcal{P}}_{ij - 2}^n & \text{for} ~ i \leqslant j.
  \end{cases}
\end{equation*}

For $\alpha > 0$, we have $\Psi_j(0) = 0$ and $\lim\limits_{x \to +\infty} \Psi_j(x) = 0$ for any $j$; therefore, the matrix $\tilde{\mathcal{P}}$ is skew-symmetric ($\tilde{\mathcal{P}} = -\tilde{\mathcal{P}}^\top$), and
\begin{equation}\label{eq37}
  \mathcal{P}_{ij} = \frac{\tilde{\mathcal{P}}_{ij}}{\sqrt{d_i d_j}},
\end{equation}
where
\begin{equation*}
  \tilde{\mathcal{P}}_{ij} = \begin{cases}
    \displaystyle 0 & \text{for} ~ i = j, \\
    \displaystyle -\frac{1}{2} \, \Delta_{ij} + \frac{1}{2} \, \Delta_{ij - 1} + \frac{(j - 1)(\alpha + j - 1)}{2} \, \Delta_{ij - 2} \\
    \displaystyle \ \ \ {} - (\alpha + 2j - 1) \tilde{\mathcal{P}}_{ij - 1} - (j - 1)(\alpha + j - 1) \tilde{\mathcal{P}}_{ij - 2} & \text{for} ~ i < j,\\
    \displaystyle -\tilde{\mathcal{P}}_{ji} & \text{for} ~ i > j.
  \end{cases}
\end{equation*}

For $\alpha > n - 1$, the 2D-NTF of the $n$th-order differentiating link can be found as follows:
\begin{equation}\label{eq38}
  \mathcal{P}_{ij}^n = \frac{\tilde{\mathcal{P}}_{ij}^n}{\sqrt{d_i d_j}},
\end{equation}
where
\begin{equation*}
  \tilde{\mathcal{P}}_{ij}^n = \begin{cases}
    \displaystyle \Delta_{ij} & \text{for} ~ n = 0, \\
    \displaystyle \sum\limits_{k = 0}^n {C_n^k \biggl(-\frac{1}{2} \biggr)^{n - k} \biggl( \frac{\alpha}{2} \biggr)^{[k]} \Gamma(\alpha - k + 1)} & \text{for} ~ i = j = 0, ~ n = 2m \neq 0, \\
    \displaystyle 0 & \text{for} ~ i = j, ~ n = 2m + 1, \\
    \displaystyle -\frac{1}{2} \tilde{\mathcal{P}}_{ij}^{n - 1} + \frac{1}{2} \tilde{\mathcal{P}}_{ij - 1}^{n - 1} + \frac{(j - 1)(\alpha + j - 1)}{2} \, \tilde{\mathcal{P}}_{ij - 2}^{n - 1} \\
    \displaystyle \ \ \ {} - (\alpha + 2j - 1) \tilde{\mathcal{P}}_{ij - 1}^n - (j - 1)(\alpha + j - 1) \tilde{\mathcal{P}}_{ij - 2}^n & \text{for} ~ i < j, \\
    \displaystyle (-1)^n \tilde{\mathcal{P}}_{ji}^n & \text{for} ~ i > j.
  \end{cases}
\end{equation*}

For even $\alpha$ $(0 < \alpha \leqslant n - 1)$, we should calculate the elements $\tilde{\mathcal{P}}_{i0}^n$ $(i = 0,1,\ldots)$ by rule~\eqref{eqP3} and then use the recurrence relation
\begin{equation}\label{eq39}
  \tilde{\mathcal{P}}_{ij + 1}^n = -\frac{1}{2} \, \tilde{\mathcal{P}}_{ij + 1}^{n - 1} + \frac{1}{2} \, \tilde{\mathcal{P}}_{ij}^{n - 1} + \frac{j (\alpha + j)}{2} \, \tilde{\mathcal{P}}_{ij - 1}^{n - 1} - (\alpha + 2j + 1) \tilde{\mathcal{P}}_{ij}^n - j (\alpha + j) \tilde{\mathcal{P}}_{ij - 1}^n.
\end{equation}
For other values of $\alpha$, the matrix $\tilde{\mathcal{P}}^n$ is not defined.

Integrating~\eqref{eq33}, we find an expression connecting the Laguerre functions and their antiderivatives:
\begin{align*}
  \int_0^x {\Psi_{j + 1}(\xi) d\xi} & = -2 \bigl( \Psi_{j + 1}(x) + (\alpha + 2j + 1) \Psi_j(x) + j (\alpha + j) \Psi_{j - 1}(x) \bigr) \\
  & \ \ \ {} + \int_0^x {\Psi_j(\xi) d\xi} + j (\alpha + j) \int_0^x {\Psi_{j - 1}(\xi) d\xi},
\end{align*}
hence
\begin{equation}\label{eq40}
  \tilde P_{ij + 1}^{-1} = -2 \bigl( \Delta_{ij + 1} + (\alpha + 2j + 1) \Delta_{ij} + j (\alpha + j) \Delta_{ij - 1} \bigr) + \tilde P_{ij}^{-1} + j (\alpha + j) \tilde P_{ij - 1}^{-1},
\end{equation}
and the elements of the non-normalized 2D-NTF of the $n$th-order integrating link can be found by the recurrence relation
\begin{equation}\label{eq41}
  \tilde P_{ij + 1}^{-n} = -2 \bigl( \tilde P_{ij + 1}^{-n + 1} + (\alpha + 2j + 1) \tilde P_{ij}^{-n + 1} + j (\alpha + j) \tilde P_{ij - 1}^{-n + 1} \bigr) + \tilde P_{ij}^{-n} + j (\alpha + j) \tilde P_{ij - 1}^{-n}.
\end{equation}

The initial conditions $\tilde P_{i0}^{-1}$ and $\tilde P_{i0}^{-n}$ are calculated by rules~\eqref{eqP4} and~\eqref{eqP5}, respectively.

Formulae~\eqref{eq4} and~\eqref{eq32} coincide up to the notation of the functions; therefore, the 2D-NTF of the amplifying link in the basis of Laguerre functions can be calculated by formulae~\eqref{eq19},~\eqref{eq20}, or~\eqref{eq23}, depending on the transfer coefficient. Relation~\eqref{eq24} for the elements of the 3D-NTF of the multiplying link also remains valid, but the initial conditions should be calculated either by rule~\eqref{eqP7} or as the 2D-NTF of the amplifying link with transfer coefficient $\Psi_0(x)$.

If we set $\alpha = 0$, then
\begin{align}
  \mathcal{P}_{ij} & = \begin{cases}
    \displaystyle 0 & \text{for} ~ i > j, \\
    \displaystyle -\frac{1}{2} & \text{for} ~ i = j, \\
    \displaystyle (-1)^{i + j + 1} & \text{for} ~ i < j;
  \end{cases} \label{eq42} \\
  P_{ij} & = \begin{cases}
    \displaystyle 0 & \text{for} ~ i < j, \\
    \displaystyle \frac{1}{2} & \text{for} ~ i = j, \\
    \displaystyle (-1)^{i + j} & \text{for} ~ i > j;
  \end{cases} \label{eq43} \\
  P_{ij}^{-1} & = \begin{cases}
    0 & \text{for} ~ i < j,\\
    2 & \text{for} ~ i = j,\\
    4 & \text{for} ~ i > j,
  \end{cases} \label{eq44}
\end{align}
or, in matrix form,
\begin{equation*}
  \mathcal{P} = \left( \begin{array}{*{20}{c}}
    -\frac{1}{2} & 1 & -1 & 1 & \cdots \\
    0 & -\frac{1}{2} & 1 & -1 & \cdots \\
    0 & 0 & -\frac{1}{2} & 1 & \cdots \\
    0 & 0 & 0 & -\frac{1}{2} & \cdots \\
    \vdots & \vdots & \vdots & \vdots & \ddots
  \end{array} \right), \ \ \
  P = \left( \begin{array}{*{20}{c}}
    \frac{1}{2} & 0 & 0 & 0 & \cdots \\
    -1 & \frac{1}{2} & 0 & 0 & \cdots \\
    1 & -1 & \frac{1}{2} & 0 & \cdots \\
    -1 & 1 & -1 & \frac{1}{2} & \cdots \\
    \vdots & \vdots & \vdots & \vdots & \ddots
  \end{array} \right),
\end{equation*}
\begin{equation*}
  P^{-1} = \left( \begin{array}{*{20}{c}}
    2 & 0 & 0 & 0 & \cdots \\
    4 & 2 & 0 & 0 & \cdots \\
    4 & 4 & 2 & 0 & \cdots \\
    4 & 4 & 4 & 2 & \cdots \\
    \vdots & \vdots & \vdots & \vdots & \ddots
  \end{array} \right).
\end{equation*}

\noeqref{eq42, eq43, eq44}

\section{Hermite Polynomials}\label{secHermPol}

To analyze control systems in the case where the domain of variation of some variable is the entire real line, we use Hermite polynomials with parameters $m$ and $D > 0$ as a basis of the space $L_2((-\infty,+\infty))$ (see~\cite{Ref5}):
\begin{equation}\label{eq45}
  H_j^{m,D}(x) = (-1)^j \, \me^{\frac{(x - m)^2}{2D}} \, \frac{d^j}{dx^j} \, \me^{-\frac{(x - m)^2}{2D}}, \ \ \ G_j^{m,D}(x) = D^j H_j^{m,D}(x),
\end{equation}
for which the following recurrence relations are valid (to derive recurrence relations for Hermite polynomials and 2D-NTFs of elementary links, we omit the indices $m$ and $D$):
\begin{equation}\label{eq46}
  \begin{aligned}
    H_{j + 1}(x) & = \frac{x - m}{D} \, H_j(x) - \frac{j}{D} \, H_{j - 1}(x), & H_0(x) & = 1, \\
    G_{j + 1}(x) & = (x - m) G_j(x) - jD G_{j - 1}(x), & G_0(x) & = 1.
  \end{aligned}
\end{equation}

The polynomials $H_j(\cdot)$ and $G_j(\cdot)$ form a biorthogonal system in $L_2((-\infty,+\infty))$~\cite{Ref6} with weight $\omega(x) = (1 / \sqrt{2\pi D}) \, \me^{-\frac{(x - m)^2}{2D}}$, while
\begin{equation*}
  \bigl( H_i(x),G_j(x) \bigr)_{L_2((-\infty,+\infty);\omega(x))} = \int_{-\infty}^{+\infty} {\omega(x) H_i(x) G_j(x) dx} = \begin{cases}
    j! & \text{for} ~ i = j, \\
    0 & \text{for} ~ i \neq j.
  \end{cases}
\end{equation*}

However, the use of a biorthogonal system complicates the determination of the spectral characteristics, since in this case some properties of the 2D-NTFs of elementary links fail to hold, e.g., the symmetry of the 2D-NTF of the amplifying link. For this reason, we use only the polynomials $G_j(\cdot)$:
\begin{equation*}
  \bigl( G_i(x),G_j(x) \bigr)_{L_2((-\infty,+\infty);\omega(x))} = \int_{-\infty}^{+\infty} {\omega(x) G_i(x) G_j(x) dx} = \begin{cases}
    j! \, D^j & \text{for} ~ i = j, \\
    0 & \text{for} ~ i \neq j.
  \end{cases}
\end{equation*}
Let
\begin{equation}\label{eq47}
  g_j(x) = \frac{G_j(x)}{\sqrt{h_j}} \ \ \ (j = 0,1,\ldots),
\end{equation}
where
\begin{equation}\label{eq48}
  h_j = j! \, D^j.
\end{equation}
Then the system of functions $\{g_j(\cdot)\}_{j = 0}^{+\infty}$ forms an orthonormal basis in $L_2((-\infty,+\infty);\omega(\cdot))$. The first few Hermite polynomials are given by
\begin{align*}
  G_0(x) & = 1, \\
  G_1(x) & = x - m, \\
  G_2(x) & = x^2 - 2mx + m^2 - D, \\
  G_3(x) & = x^3 - 3m x^2 + (3 m^2 - 3D) x - m^3 + 3mD, \ \ \ \dots
\end{align*}

\begin{figure}[ht]
  \centering
  \includegraphics[scale = 1.0]{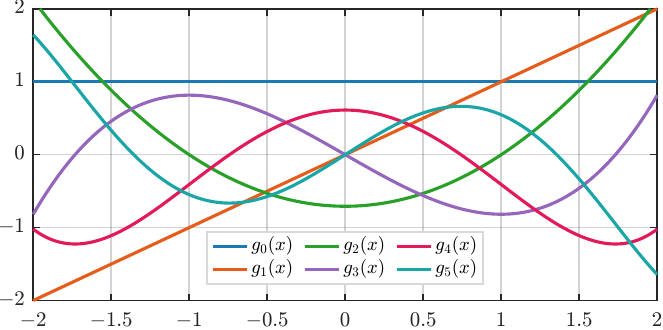}
  \vskip -1ex
  \caption{\mbox{Plots of normalized Hermite polynomials $g_0(x), g_1(x), \ldots, g_5(x)$ for $m = 0$ and $D = 1$.}}
\end{figure}

\section{Spectral Characteristics of Elementary Links \\ with Respect to Hermite Polynomials}\label{secHermPolSpec}

Using definition~\eqref{eq45} and equation~\eqref{eq46}, we can establish a relation between the Hermite polynomials and their derivatives, namely
\begin{equation}\label{eq49}
  G'_j(x) = j G_{j - 1}(x).
\end{equation}

On this basis, we write the relation for the elements of the non-normalized 2D-NTF of the differentiating link of the second kind with respect to the Hermite polynomials:
\begin{equation}\label{eq50}
  \tilde{\mathcal{P}}_{ij} = j \Delta_{ij - 1},
\end{equation}
where
\begin{equation}\label{eq51}
  \Delta_{ij} = \begin{cases}
    h_j & \text{for} ~ i = j, \\
    0 & \text{for} ~ i \neq j.
  \end{cases}
\end{equation}
That is, only the elements $\tilde{\mathcal{P}}_{ij}$ at $i = j - 1$ are nonzero in the matrix. Multiplying $\tilde{\mathcal{P}}_{ij}$ by the normalizing factor, we obtain the formula for the matrix $\mathcal{P}$:
\begin{equation}\label{eq52}
  \mathcal{P}_{ij} = \frac{\tilde{\mathcal{P}}_{ij}}{\sqrt{h_i h_j}}.
\end{equation}

By differentiating~\eqref{eq49}, it is easy to find a formula for the elements of the 2D-NTF of the $n$th-order differentiating link:
\begin{equation}\label{eq53}
  \mathcal{P}_{ij}^n = \frac{\tilde{\mathcal{P}}_{ij}^n}{\sqrt{h_i h_j}},
\end{equation}
where
\begin{equation*}
  \tilde{\mathcal{P}}_{ij}^n = \begin{cases}
    \displaystyle \Delta_{ij} & \text{for} ~ n = 0, \\
    \displaystyle j \tilde{\mathcal{P}}_{ij - 1}^{n - 1} & \text{for} ~ n > 0,
  \end{cases}
\end{equation*}
or
\begin{equation*}
  \tilde{\mathcal{P}}_{ij}^n = j^{[n]} \Delta_{ij - n}.
\end{equation*}

We use~\eqref{eq49} to derive the relation between the elements of the 2D-NTF of the integrating link. After integrating, we obtain
\begin{equation*}
  G_{j + 1}(x) - G_{j + 1}(0) = (j + 1) \int_0^x {G_j(\xi) d\xi},
\end{equation*}
hence
\begin{equation}\label{eq54}
  P_{ij}^{-1} = \frac{\tilde P_{ij}^{-1}}{\sqrt{h_i h_j}},
\end{equation}
where
\begin{equation*}
  \tilde P_{ij}^{-1} = \frac{1}{j + 1} \, \bigl( \Delta_{ij + 1} - \Delta_{i0} G_{j + 1}(0) \bigr),
\end{equation*}
and similarly
\begin{equation}\label{eq55}
  P_{ij}^{-n} = \frac{\tilde P_{ij}^{-n}}{\sqrt{h_i h_j}},
\end{equation}
where
\begin{equation*}
  \tilde P_{ij}^{-n} = \begin{cases}
    \displaystyle \Delta_{ij} & \text{for} ~ n = 0, \\
    \displaystyle \frac{1}{j + 1} \biggl( \tilde P_{ij + 1}^{-n + 1} - \frac{\tilde A_{i0}^{n - 1}}{(n - 1)!} \, G_{j + 1}(0) \biggr) & \text{for} ~ n > 0,
  \end{cases}
\end{equation*}
and $\tilde A_{ij}^n$ are the elements of the non-normalized 2D-NTF of the amplifying link with transfer coefficient $w(x) = x^n$ (the corresponding relation is given below). We first consider the case $w(x) = (x - m)^n$. Taking~\eqref{eq46} into account, we have
\begin{equation*}
  (x - m)^{n + 1} G_i(x) G_j(x) = (x - m)^n G_i(x) G_{j + 1}(x) + (x - m)^n j D G_i(x) G_{j - 1}(x);
\end{equation*}
consequently, for the elements of the non-normalized 2D-NTF of the amplifying link with transfer coefficient $w(x) = (x - m)^n$, the relation
\begin{equation*}
  \hat A_{ij}^n = \begin{cases}
    \displaystyle \Delta_{ij} & \text{for} ~ n = 0, \\
    \displaystyle 0 & \text{for} ~ |i - j| > n, \\
    \displaystyle \hat A_{ij + 1}^{n - 1} + j D \hat A_{ij - 1}^{n - 1} & \text{for} ~ i \leqslant j, \\
    \displaystyle \hat A_{ji}^n & \text{for} ~ i > j
  \end{cases}
\end{equation*}
holds. Then, using the Taylor expansion of the function $w(x) = x^n$ in powers of $(x - m)$, we obtain the expression for the elements of the matrix $\tilde A^n$:
\begin{equation*}
  \tilde A_{ij}^n = \sum\limits_{k = 0}^n {C_n^k m^{n - k} \hat A_{ij}^k},
\end{equation*}
hence
\begin{equation}\label{eq56}
  A_{ij}^n = \frac{\tilde A_{ij}^n}{\sqrt{h_i h_j}}.
\end{equation}

By analogy with~\eqref{eq19},~\eqref{eq20},~\eqref{eq24}, and~\eqref{eq25}, we can write the relation for the elements of the 2D-NTF of the amplifying link with an arbitrary transfer coefficient:
\begin{equation}\label{eq57}
  W_{ij} = \frac{\tilde W_{ij}}{\sqrt{h_i h_j}},
\end{equation}
where
\begin{equation*}
  \tilde W_{ij + 1} = \tilde W_{i + 1j} + i D \tilde W_{i - 1j} - j D \tilde W_{ij - 1},
\end{equation*}
and for the elements of the 3D-NTF of the multiplying link:
\begin{equation}\label{eq58}
  V_{ijk} = \frac{\tilde V_{ijk}}{\sqrt{h_i h_j h_k}},
\end{equation}
where
\begin{equation*}
  \tilde{V}_{ijk} = \begin{cases}
    \displaystyle 0 & \text{for} ~ |i'-j'| > k', \\
    \displaystyle \Delta_{i'j'} & \text{for} ~ k' = 0, \\
    \displaystyle \tilde{V}_{i' j'+1 k'-1} + j' D \tilde{V}_{i' j'-1 k'-1} - (k'-1) D \tilde{V}_{i'j'k'-2} & \text{for} ~ k' > 0,
  \end{cases}
\end{equation*}
and $(i',j',k')$ is a permutation of the indices $(i,j,k)$ such that $i' \geqslant j' \geqslant k'$.

In the particular case $m = 0$ and $D = 1$, the expressions for the elements of the 2D-NTFs of the differentiating and integrating links take the form
\begin{align}
  \mathcal{P}_{ij} & = \begin{cases}
    \sqrt j & \text{for} ~ i = j - 1, \\
    0 & \text{for} ~ i \neq j - 1;
  \end{cases} \label{eq59} \\
  P_{ij} & = \begin{cases}
    \displaystyle \sqrt j & \text{for} ~ i = j - 1, \\
    \displaystyle (-1)^{k + s} \sqrt{\frac{(2k - 1)!! \, (2s - 1)!!}{2\pi (2k)!! \, (2s)!!}} & \text{for} ~ i = 2k, ~ j = 2s, \\
    \displaystyle 0 & \text{for} ~ i \neq j - 1, ~ i \neq 2k ~ \vee ~ j \neq 2s;
  \end{cases} \label{eq60} \\
  P_{ij}^{-1} & = \begin{cases}
    \displaystyle (-1)^{k + 1} \sqrt{\frac{(2k - 1)!!}{2k (2k)!!}} & \text{for} ~ i = 0, ~ j = 2k - 1, \\
    \displaystyle 0 & \text{for} ~ i \neq 0 ~ \vee ~ j \neq 2k - 1, ~ i \neq j + 1,\\
    \displaystyle \frac{1}{\sqrt i} & \text{for} ~ i = j + 1,
  \end{cases} \label{eq61}
\end{align}
i.e.,
\begin{equation*}
  \mathcal{P} = \left( \begin{array}{*{20}{c}}
    0 & 1 & 0 & 0 & \cdots \\
    0 & 0 & \sqrt 2 & 0 & \cdots \\
    0 & 0 & 0 & \sqrt 3 & \cdots \\
    0 & 0 & 0 & 0 & \cdots \\
    \vdots & \vdots & \vdots & \vdots & \ddots
  \end{array} \right), \ \ \
  P = \left( \begin{array}{*{20}{c}}
    \frac{1}{\sqrt{2\pi}} & 1 & -\frac{1}{2\sqrt \pi} & 0 & \cdots \\
    0 & 0 & \sqrt 2 & 0 & \cdots \\
    -\frac{1}{2\sqrt \pi} & 0 & \frac{1}{2\sqrt{2\pi}} & \sqrt 3 & \cdots \\
    0 & 0 & 0 & 0 & \cdots \\
    \vdots & \vdots & \vdots & \vdots & \ddots
  \end{array} \right),
\end{equation*}
\begin{equation*}
  P^{-1} = \left( \begin{array}{*{20}{c}}
    0 & \frac{1}{2} & 0 & -\frac{3}{4\sqrt 6} & \cdots \\
    1  & 0 & 0 & 0 & \cdots \\
    0 & \frac{1}{\sqrt 2} & 0 & 0 & \cdots \\
    0 & 0 & \frac{1}{\sqrt 3} & 0 & \cdots \\
    \vdots & \vdots & \vdots & \vdots & \ddots
  \end{array} \right).
\end{equation*}

\noeqref{eq59, eq60, eq61}

\section{Hermite Functions}

Based on~\eqref{eq45}, we define Hermite functions that are orthogonal on the entire real line with weight $\mu(x) = 1$:
\begin{equation}\label{eq62}
  \Phi_j(x) = \frac{1}{\sqrt[4]{2\pi D}} \, \me^{-\frac{(x - m)^2}{4D}} G_j(x).
\end{equation}
Then
\begin{equation}\label{eq63}
  \Phi_{j + 1}(x) = (x - m) \Phi_j(x) - jD \Phi_{j - 1}(x), \ \ \ \Phi_0(x) = \frac{1}{\sqrt[4]{2\pi D}} \, \me^{-\frac{(x - m)^2}{4D}},
\end{equation}
\begin{equation*}
  \bigl( \Phi_i(\cdot),\Phi_j(\cdot) \bigr)_{L_2((-\infty,+\infty))} = \int_{-\infty}^{+\infty} {\Phi_i(x) \Phi_j(x) dx} = \begin{cases}
    h_j & \text{for} ~ i = j, \\
    0 & \text{for} ~ i \neq j,
  \end{cases}
\end{equation*}
and therefore the functions
\begin{equation}\label{eq64}
  \phi_j(x) = \frac{\Phi_j(x)}{\sqrt{h_j}} \ \ \ (j = 0,1,\ldots),
\end{equation}
where $h_j$ is calculated by~\eqref{eq48}, form an orthonormal basis in $L_2((-\infty,+\infty))$.

\begin{figure}[ht]
  \centering
  \includegraphics[scale = 1.0]{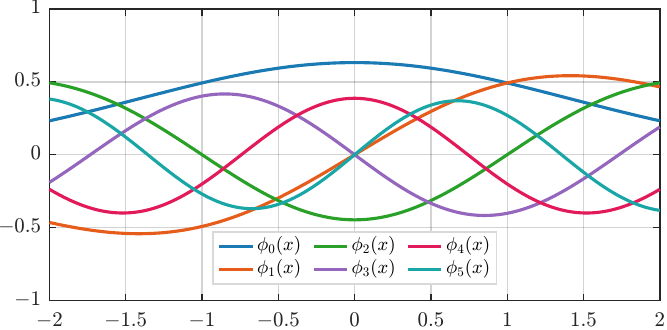}
  \vskip -1ex
  \caption{Plots of normalized Hermite functions $\phi_0(x), \phi_1(x), \ldots, \phi_5(x)$ for $m = 0$ and $D = 1$.}
\end{figure}

\section{Spectral Characteristics of Elementary Links \\ in the Basis of Hermite Functions}\label{secHermFun}

The Hermite functions and their derivatives are related by
\begin{equation}\label{eq65}
  \Phi'_j(x) = \frac{j}{2} \, \Phi_{j - 1}(x) - \frac{1}{2D} \, \Phi_{j + 1}(x),
\end{equation}
which allows one to find the matrix of the 2D-NTF of the differentiating link of the second kind:
\begin{equation}\label{eq66}
  \mathcal{P}_{ij} = \frac{\tilde{\mathcal{P}}_{ij}}{\sqrt{h_i h_j}},
\end{equation}
where
\begin{equation*}
  \tilde{\mathcal{P}}_{ij} = \frac{j}{2} \, \Delta_{ij-1} - \frac{1}{2D} \, \Delta_{ij+1},
\end{equation*}
and, for the $n$th-order differentiating link,
\begin{equation}\label{eq67}
  \mathcal{P}_{ij}^n = \frac{\tilde{\mathcal{P}}_{ij}^n}{\sqrt{h_i h_j}},
\end{equation}
where
\begin{equation*}
  \tilde{\mathcal{P}}_{ij}^n = \begin{cases}
    \displaystyle \Delta_{ij} & \text{for} ~ n = 0, \\
    \displaystyle \frac{j}{2} \, \tilde{\mathcal{P}}_{ij - 1}^{n - 1} - \frac{1}{2D} \, \tilde{\mathcal{P}}_{ij + 1}^{n - 1} & \text{for} ~ n > 0.
  \end{cases}
\end{equation*}
Since
\begin{equation*}
  \lim\limits_{x \to -\infty} \Phi_j^{(n)}(x) = \lim\limits_{x \to +\infty} \Phi_j^{(n)}(x) = 0,
\end{equation*}
the matrix $\tilde{\mathcal{P}}^n$ is symmetric or skew-symmetric depending on the order $n$, namely $\tilde{\mathcal{P}}_{ij}^n = (-1)^n \tilde{\mathcal{P}}_{ji}^n$. This property makes it possible to speed up the calculation of $\tilde{\mathcal{P}}^n$.

Integrating both sides of~\eqref{eq65} and applying rule~\eqref{eqP4}, we obtain the recurrence relation for the non-normalized 2D-NTF of the integrating link:
\begin{equation}\label{eq68}
  \tilde P_{ij + 1}^{-1} = -2D \Delta_{ij} + j D \tilde P_{ij - 1}^{-1} + 2D \tilde X_i^0 \Phi_j(0),
\end{equation}
and from~\eqref{eqP5} it follows that
\begin{equation}\label{eq69}
  \tilde P_{ij + 1}^{-n} = -2D \tilde P_{ij}^{-n+1} + j D \tilde P_{ij - 1}^{-n} + 2D \, \frac{\tilde X_i^{n - 1}}{(n - 1)!} \, \Phi_j(0),
\end{equation}
where $\tilde X_i^n$ denotes the elements of the non-normalized non-stationary spectral characteristic of the function $f(x) = x^n$ (see Appendix); to calculate them, we use relations~\eqref{eq63},~\eqref{eq65}, and the Taylor expansion of $w(x) = x^n$ in powers of $(x - m)$:
\begin{equation*}
  \tilde X_i^n = \sum\limits_{k = 0}^n {C_n^k m^{n - k} \hat X_i^k},
\end{equation*}
where
\begin{equation*}
  \hat X_i^n = \begin{cases}
    \displaystyle \sqrt[4]{8\pi D} & \text{for} ~ n = 0, ~ i = 0, \\
    \displaystyle (i - 1) D \hat X_{i - 2}^n & \text{for} ~ n = 0, ~ i > 0, \\
    \displaystyle \hat X_{i + 1}^{n - 1} + i D \hat X_{i - 1}^{n - 1} & \text{for} ~ n > 0.
  \end{cases}
\end{equation*}

The initial conditions for~\eqref{eq68} and~\eqref{eq69} in the general case should be calculated directly by rules~\eqref{eqP4} and~\eqref{eqP5}.

To determine the 2D-NTFs of the amplifying link, formulae~\eqref{eq56} and~\eqref{eq57} are used, and for the multiplying link the relation between the elements of the matrix $\tilde V$,
\begin{equation}\label{eq70}
  \tilde V_{ijk + 1} = \tilde V_{ij + 1k} + j D \tilde V_{ij - 1k} - k D \tilde V_{ijk - 1},
\end{equation}
holds. Here, $\tilde V_{ij0}$ is determined by rule~\eqref{eqP7}.

If we set $m = 0$ and $D = 1$, then the formulae for the elements of the 2D-NTFs of the differentiating and integrating links take the form
\begin{align}
  \mathcal{P}_{ij} & = \begin{cases}
    \displaystyle \frac{\sqrt j}{2} & \text{for} ~ i = j - 1, \\
    \displaystyle 0 & \text{for} ~ i \neq j - 1, ~ i \neq j + 1, \\
    \displaystyle -\frac{\sqrt i}{2} & \text{for} ~ i = j + 1;
  \end{cases} \label{eq71} \\
  P_{ij} & = \begin{cases}
    \displaystyle \frac{\sqrt j}{2} & \text{for} ~ i = j - 1, \\
    \displaystyle -\frac{\sqrt i}{2} & \text{for} ~ i = j + 1, \\
    \displaystyle (-1)^{k + s} \sqrt{\frac{(2k - 1)!! \, (2s - 1)!!}{2\pi (2k)!! \, (2s)!!}} & \text{for} ~ i = 2k, ~ j = 2s, \\
    \displaystyle 0 & \text{for} ~ i \neq j - 1, ~ i \neq j + 1, ~ i \neq 2k ~ \vee ~ j \neq 2s;
  \end{cases} \label{eq72} \\
  P_{ij}^{-1} & = \begin{cases}
    \displaystyle 2\sqrt{\frac{(2k - 2)!!}{(2k - 1)!!}} & \text{for} ~ i = 2k - 1, ~ j = 0, \\
    \displaystyle 0 & \text{for} ~ i = 2k, ~ j = 0, \\
    \displaystyle -2\frac{\Delta_{ij - 1}}{\sqrt j} + 2 \frac{\beta_{ij - 1}}{\sqrt j} + P_{ij - 2}^{-1} \sqrt{\frac{j - 1}{j}} & \text{for} ~ j > 0,
  \end{cases} \label{eq73}
\end{align}
where
\begin{equation*}
  \Delta_{ij} = \begin{cases}
    1 & \text{for} ~ i = j, \\
    0 & \text{for} ~ i \neq j;
  \end{cases} \ \ \
  \beta_{ij} = \begin{cases}
    \displaystyle (-1)^s \sqrt{\frac{2(2k - 1)!! \, (2s - 1)!!}{(2k)!! \, (2s)!!}} & \text{for} ~ i = 2k, ~ j = 2s, \\
    \displaystyle 0 & \text{for} ~ i \neq 2k ~ \vee ~ j \neq 2s,
  \end{cases}
\end{equation*}
i.e.,
\begin{equation*}
  \mathcal{P} = \left( \begin{array}{*{20}{c}}
    0 & \frac{1}{2} & 0 & 0 & \cdots \\
    -\frac{1}{2} & 0 & \frac{\sqrt 2}{2} & 0 & \cdots \\
    0 & -\frac{\sqrt 2}{2} & 0 & \frac{\sqrt 3}{2} & \cdots \\
    0 & 0 & -\frac{\sqrt 3}{2} & 0 & \cdots \\
    \vdots & \vdots & \vdots & \vdots & \ddots
  \end{array} \right), \ \ \
  P = \left( \begin{array}{*{20}{c}}
    \frac{1}{\sqrt{2\pi}} & \frac{1}{2} & -\frac{1}{2\sqrt \pi} & 0 & \cdots \\
    -\frac{1}{2} & 0 & \frac{\sqrt 2}{2} & 0 & \cdots \\
    -\frac{1}{2\sqrt \pi} & -\frac{\sqrt 2}{2} & \frac{1}{2\sqrt{2\pi}} & \frac{\sqrt 3}{2} & \cdots \\
    0 & 0 & -\frac{\sqrt 3}{2} & 0 & \cdots \\
    \vdots & \vdots & \vdots & \vdots & \ddots
  \end{array} \right),
\end{equation*}
\begin{equation*}
  P^{-1} = \left( \begin{array}{*{20}{c}}
    0 & -2 + 2\sqrt 2 & 0 & \frac{(-2 + \sqrt 2) \sqrt 6}{3} & \cdots \\
    2 & 0 & 0 & 0 & \cdots \\
    0 & 2 & 0 & \frac{(-2 + \sqrt 2) \sqrt 3}{3} & \cdots \\
    \frac{2\sqrt 6}{3} & 0 & \frac{2\sqrt 3}{3} & 0 & \cdots \\
    \vdots & \vdots & \vdots & \vdots & \ddots
  \end{array} \right).
\end{equation*}

\noeqref{eq71, eq72, eq73}

\section{Conclusion}

In this paper, we have obtained algorithms for calculating non-stationary transfer functions of elementary links with respect to the system of Laguerre polynomials and functions, as well as Hermite polynomials and functions. These algorithms are intended for solving various applied problems of control theory using the spectral form of mathematical description of systems for semi-infinite or infinite intervals of time and phase variables, in particular, for solving the problem of probability-theoretic analysis of nonlinear stochastic systems. The choice of basis functions is determined by the conditions of a specific problem: Hermite polynomials and functions are convenient for spectral transformations with respect to phase variables, while for the time variable it is advisable to use Laguerre polynomials and functions. When solving problems by the spectral method on a computer, we can operate only with finite vectors and matrices; therefore, it is necessary to truncate the spectral characteristics of functions and operators to a certain chosen order, which affects the accuracy of the results. However, the accuracy can be improved not only by increasing the truncation order of the characteristics but also by correctly choosing the basis system. Obviously, a polynomial $P_n(\cdot)$ is best represented by a finite segment of a Fourier series in orthogonal polynomials, since in this case all coefficients of the series starting from the $(n+1)$th vanish. For approximating a probability density, it is better to use Hermite functions, while Laguerre functions are preferable for approximating functions of the form $\me^{-x} x^n$. Moreover, in the calculation we can use both Laguerre polynomials and functions for semi-infinite intervals (Hermite polynomials and functions for infinite intervals), thus monitoring the correctness and accuracy of the calculation by the spectral method~\cite{Ref2}.

\appendix

\section*{Appendix. Definition of non-stationary spectral \\ characteristics of functions and operators}

Let $\{Q_j(\cdot)\}_{j = 0}^\infty$ be a complete orthogonal system of functions in $L_2(\Omega;\sigma(\cdot))$; then any function $h(\cdot) \in L_2(\Omega;\sigma(\cdot))$ can be represented by a Fourier series converging to $h(\cdot)$ in the norm of $L_2(\Omega;\sigma(\cdot))$:
\begin{equation*}
  h(x) = \sum\limits_{j = 0}^{+\infty} {H_j \, \frac{Q_j(x)}{\sqrt{u_j}}},
\end{equation*}
where
\[
  \begin{aligned}
    u_j & = \|Q_j(\cdot)\|_{L_2(\Omega;\sigma(\cdot))}^2 = \int_\Omega {\sigma(x) Q_j^2(x) dx}, \\
    H_j & = \frac{1}{\sqrt{u_j}} \, \bigl( h(\cdot),Q_j(\cdot) \bigr)_{L_2(\Omega;\sigma(\cdot))} = \frac{1}{\sqrt{u_j}} \int_\Omega {\sigma(x) h(x) Q_j(x) dx},
  \end{aligned}
\]
and, therefore, we can associate it with a non-stationary spectral characteristic $H = (H_j)_{j = 0}^\infty$. For calculating the elements of the matrices of non-normalized non-stationary transfer functions of elementary links with respect to the system $\{Q_j(\cdot)\}_{j = 0}^\infty$, the following rules are used:

1. The differentiating link of the second kind:
\begin{equation}\label{eqP1}
  \tilde{\mathcal{P}}_{ij} = \int_\Omega {\sigma(x) Q_i(x) \, \frac{dQ_j(x)}{dx} \, dx}; \tag{A.1}
\end{equation}

2. The differentiating link of the first kind:
\begin{equation}\label{eqP2}
  \tilde P_{ij} = \sigma^*(0) Q_i(0) Q_j(0) + \tilde{\mathcal{P}}_{ij}, \tag{A.2}
\end{equation}
where $\sigma^*(\cdot)$ is the regularization of the weight function $\sigma(\cdot)$ (see~\cite{Ref3});

3. The $n$th-order differentiating link:
\begin{equation}\label{eqP3}
  \tilde{\mathcal{P}}_{ij}^n = \int_\Omega {\sigma(x) Q_i(x) \, \frac{d^n Q_j(x)}{dx^n} \, dx}; \tag{A.3}
\end{equation}

4. The integrating link:
\begin{equation}\label{eqP4}
  \tilde P_{ij}^{-1} = \int_\Omega {\sigma(x) Q_i(x) dx \int_0^x {Q_j(\xi) d\xi}}; \tag{A.4}
\end{equation}

5. The $n$th-order integrating link:
\begin{equation}\label{eqP5}
  \tilde P_{ij}^{-n} = \int_\Omega {\sigma(x) Q_i(x) dx \int_0^x {\int_0^{\xi_1} \ldots \int_0^{\xi_{n - 1}} {Q_j(\xi_n) d{\xi_n}} \ldots d{\xi_2}} d{\xi_1}}; \tag{A.5}
\end{equation}

6. The amplifying link with transfer coefficient $w(x)$:
\begin{equation}\label{eqP6}
  \tilde W_{ij} = \int_\Omega {\sigma(x) w(x) Q_i(x) Q_j(x) dx}; \tag{A.6}
\end{equation}

7. The multiplying link:
\begin{equation}\label{eqP7}
  \tilde V_{ijk} = \int_\Omega {\sigma(x) Q_i(x) Q_j(x) Q_k(x) dx}. \tag{A.7}
\end{equation}

To obtain normalized non-stationary transfer functions, the elements calculated by rules~\eqref{eqP1}--\eqref{eqP6} should be multiplied by $1 / \sqrt{u_i u_j}$, and the elements calculated by rule~\eqref{eqP7} should be multiplied by $1 / \sqrt{u_i u_j u_k}$.

\section*{Author's Notes}

The results of this paper were used, e.g., in the following studies:

\vskip 1ex

\begin{itemize}
  \item Rybakov, K.A.; Sotskova, I.L. Spectral method for analysis of switching diffusions. \textit{IEEE Trans. Autom. Control} \textbf{2007}, \textit{52}, 1320--1325. \\ \url{https://doi.org/10.1109/TAC.2007.900841}
  \item Panteleev, A.V.; Rybakov, K.A. Analyzing nonlinear stochastic control systems in the class of generalized characteristic functions. \textit{Autom. Remote Control} \textbf{2011}, \textit{72}, 393--404. \\ \url{https://doi.org/10.1134/S0005117911020159}
  \item Kozhevnikov, A.S.; Rybakov, K.A. Analysis of nonlinear stochastic systems with jumps generated by Erlang flow of events. \textit{Open J. Appl. Sci.} \textbf{2013}, \textit{3}, 1--7. \\ \url{https://doi.org/10.4236/ojapps.2013.31001}      
  \item Baghdasaryan, G.Y.; Mikilyan, M.A.; Panteleev, A.V.; Rybakov, K.A. Spectral method for analysis of diffusions and jump diffusions. In \textit{Smart Innovation, Systems and Technologies}; Springer: Singapore, 2020; Volume 173, pp. 293--314. \\ \url{https://doi.org/10.1007/978-981-15-2600-8_21}
\end{itemize}


\begin{thebibliography}{9}

\bibitem{Ref1}
Tikhonov, V.I.; Mironov, M.A. \textit{Markov Processes}; Soviet Radio: Moscow, USSR, 1977. (In~Russian)

\bibitem{Ref2}
Solodovnikov, V.V.; Semenov, V.V. \textit{Spectral Theory of Nonstationary Control Systems}; Nauka: Moscow, USSR, 1974. (In~Russian)

\bibitem{Ref3}
Semenov, V.V.; Rybin, V.V. \textit{Algorithms and Software for Nonstationary Discrete-Continuous Aircraft Control Systems by the Spectral Method}; MAI: Moscow, USSR, 1984. (In~Russian)

\bibitem{Ref4}
Jackson, D. \textit{Fourier Series and Orthogonal Polynomials}; GIIL: Moscow, USSR, 1948. (In~Russian)

\bibitem{Ref5}
Pugachev, V.S.; Sinitsyn, I.N. \textit{Stochastic Differential Systems: Analysis and Filtering}; Nauka: Moscow, USSR, 1990. (In~Russian)

\bibitem{Ref6}
Pugachev, V.S. \textit{Lectures on Functional Analysis}; MAI: Moscow, Russia, 1996. (In~Russian)

\end{thebibliography}
\end{document}